# Model-Based Conformance of Manifest-Keyed Episodic Logs and Signed Snapshots

**Xue QIN[1], Simin LUAN[2], Cong YANG[3*] & Zhijun LI[2*]**

*1 School of Software, Harbin Institute of Technology, Harbin, China*

*2 School of Computer Science and Technology, Harbin Institute of Technology, Harbin, China*

*3 School of Future Science and Engineering, Soochow University, Suzhou, China*

**Corresponding authors: cong.yang@suda.edu.cn (C. Yang); lizhijun_os@hit.edu.cn (Z. Li)*

**Abstract.** When a planned update changes a declared configuration, a long-running service needs to decide whether to reopen an existing event-log partition or select a new one. We specify that decision with a transition model for a manifest-keyed SQLite log. A managed binding layer persists each key's retention capacity and refuses inconsistent requests. The reference append and reopen operations match the ordered-list model over 3,072 five-step traces. A second campaign exercises managed binding over 6,250 traces, including revisiting a previous key and rejecting a capacity change. Three targeted controls expose incorrect retention, ordering and reopen behaviour. Five manifest encoding vectors agree in Python and JavaScript. For offline restoration, a transported signed receipt checks the archive before import and the individual files before publication. The restore model derives one refusal case per gate. The observed prefixes match the predictions, and each fresh-path refusal leaves the destination absent. The file-change and rename tests use controlled injection. In a local round trip after 1,000 writes, read-only inspection verifies all 50 retained rows and confirms the signed files are unchanged. The experiments cover sequential operations and controlled refusal cases for a closed local snapshot.

**Keywords.** Model-based testing, runtime state, episodic logs, configuration identity, signed snapshots

## 1 Introduction

An operator replacing a component in a long-running service needs to decide whether the replacement can reuse the retained event log. The question arises in modular systems such as ROS 2 [1], and around learned components whose updates can affect surrounding software [2]. The NIST AI risk management framework places such decisions in a broader lifecycle context [3]. We study the storage decision at the point where a configuration is declared and a closed log is available for restore.

AEROS models each robot as a single persistent agent [4]. We represent only the configuration the storage component uses to select a partition. The earlier public artifact provides the identity encoder, log and local importer [5]. The modeling contribution is a specification for choosing and checking that partition during a planned update. The specification distinguishes changes to recorded events, changes to the declared configuration and offline restoration of a signed snapshot. We test which committed records remain available across these changes. The earlier artifact implements local import. The present model exposes the stages at which an update can refuse, and derives checks that distinguish when a directory can become visible or be reused. The evaluation uses a SQLite reference component and makes no claim about the behaviour of a learned model or a deployed robot.

We examine two questions. Which partition does a declared configuration select after an update, and when does the system accept the caller's proposed retention capacity? Which checks let the caller decide whether the installed snapshot is the one expected for that configuration? We answer the first with a model and managed binding layer, and the second with a signed restore receipt and staged verification before publication. The restore model derives the required failure cases and expected observations for the local implementation.

# 2 Related work

## 2.1 Runtime models and assurance

Models@run.time research studies representations of a running system and their connection to it [6]. For example, run-time threat models can distinguish design-level types from deployment instances and use the latter in ongoing risk assessment [7]. Our representation is narrower. A configuration manifest produces a key used by the live event store, and the import routine evaluates two predicates over a signed snapshot. The configuration is supplied by the caller. This model does not infer threats, track changes to the environment or drive a feedback controller.

## 2.2 Episodic memory and migration

Memory systems differ in how they store, retrieve and reuse previous interactions [8]. MemGPT manages a hierarchy of memory, Generative Agents retrieve and reflect over a memory stream, and Voyager retains executable skills [9, 10, 11]. Reflexion, A-MEM and Mem0 examine feedback, organisation and retrieval [12, 13, 14]. Earlier work on virtual and robot companions already considered episodic history for migration across embodiments [15]. Our state model focuses on the observable behaviour of a bounded event partition and on verification of a snapshot against its declared manifest.

Portable Agent Memory addresses transfer across heterogeneous agents with entry-level provenance [16]. The runtime-independent Enoch architecture specifies a wider continuity contract, including host changes, retained executable state and fenced transfer of continuation authority [17]. The same-manifest snapshot studied here is concerned with a specific SQLite log. Enoch validates checkpoint state before target mutation and requires failed conversions before activation to restore modified files or leave the target inactive. Here the observable is the visibility of a closed SQLite log at a fresh local path. Our prior work on semantic consolidation applies the same hash-input reasoning to a different memory layer [18]. The present evaluation covers append and reopen in a bounded event partition and offline transfer of a closed snapshot. A manifest digest alone does not establish behavioural equivalence. Model-transition experiments have reported behavioural changes even with externally retained state [19].

Table 1 summarizes the closest mechanisms and the evidence each provides.

Table 1. Scope of the closest approaches and the present study.

| Work | Continuity or transfer unit | Evidence addressed |
| --- | --- | --- |
| Ho et al. [15] | Episodic history across embodiments. | Companion architecture and migration scenario. |
| Portable Agent Memory [16] | Memory entries exchanged across agents. | Transfer pilots and entry-level integrity checks. |
| Enoch [17] | Executable state and continuation authority. | Bounded runtime substitutions and checkpointed cross-host continuation. |
| Semantic consolidation [18] | Derived facts outside the manifest digest. | Manifest-digest invariance under consolidation and a changed-input control. |
| Model transition [19] | Agent state retained across model changes. | Observed behavioural differences after transition. |
| Earlier reference implementation [5] | Keyed SQLite log and signed local archive. | Regression suite and a historical timing series. |
| This study | Committed partition selected by a declared configuration. | Registered capacity, finite conformance and staged restore checks generated from the model. |

### 2.3 Configuration identity and storage evolution

Nix assigns hash-derived paths to component instances so versions can coexist [20]. The key here selects a mutable event partition rather than a component instance. Database schema-refactoring work synthesizes equivalent programs across schemas [21]. Our policy keeps earlier records under their original key and refuses an incompatible capacity. It leaves any conversion of those records to a separate migration. For SQLite, an online backup supplies a database snapshot [22]. The planned-update workflow below starts from a closed file and checks which configuration and retained log can be opened.

Kafka's log compaction retains a latest value for each message key within a topic partition [23]. Our key identifies a configuration partition with a fixed capacity for events retained in insertion order. The policy serves bounded history rather than reconstruction by replay. File-system persistence properties vary across file systems and affect update protocols [24]. Our publication condition concerns visibility after a successful local rename during ordinary execution. A restart after power loss requires a separate protocol and evidence.

### 2.4 Signed software artifacts

Sigstore and in-toto illustrate distinct ways to authenticate software supply-chain artifacts and metadata [25, 26]. In-toto records artifact digests in signed link metadata and supports client-side inspection [26]. Our offline workflow uses signed per-file digests for an installed SQLite snapshot. The caller separately checks the expected configuration and retained records. The Update Framework addresses key compromise and update freshness [27]. Our workflow assumes a trusted key and a caller-provided expected configuration and retained state. Key provisioning and deployment authorization remain caller responsibilities.

# 3 Runtime state model

## 3.1 State and transition semantics

Definition 1 (state). A configuration has a manifest $M$ with seven fields: system_prompt, env_policies_hash, policy_rules_hash, ecm_registry_hash, persona_hash, runtime_version and schema_version. Let $H$ hash the compact, sorted-key UTF-8 JSON representation with SHA-256 and let $k = H(M)$. All fields are strings. The capability-registry field hashes a sorted list of names and retains duplicates. This keeps a name-stable implementation change outside the key, which describes the declared capability interface. The key gives no evidence that the implementation behind a name is unchanged.

The reference encoding sorts object keys, emits compact JSON with no added whitespace and escapes U+007F and non-ASCII code units with lowercase hexadecimal JSON escapes. Supplementary code points use surrogate pairs. The encoder applies no Unicode normalization. Capability names are sorted by Unicode code-point order before encoding. Sorting by UTF-16 code units can give a different order. The ASCII output is also UTF-8. The supplied vectors specify the exact bytes and digest for ordinary text, escapes, combining characters, duplicates and an empty name list. This encoding belongs to the current manifest schema.

For a fixed database, let $L$ map identity keys to ordered sequences of committed event records. The state consists of $L$ and a finite set of views. Each view has a manifest $M$, a binding $k$ and capacity $c$ greater than zero. Each observed view is open at operation boundaries. A record contains a timestamp, kind, optional intent identifier, summary and JSON payload. Within one execution, each key is assigned a single fixed capacity. Order means committed insertion order within a partition, as represented by the SQLite row identifier. The event timestamp is data. An empty initial state has no active views, no capacities and no retained rows. An adopted legacy database starts with its existing sequences and empty view and capacity maps. The abstract initial bindings are supplied by Bind. In the baseline implementation the caller supplies them directly. Figure 1 shows how a manifest selects a partition.

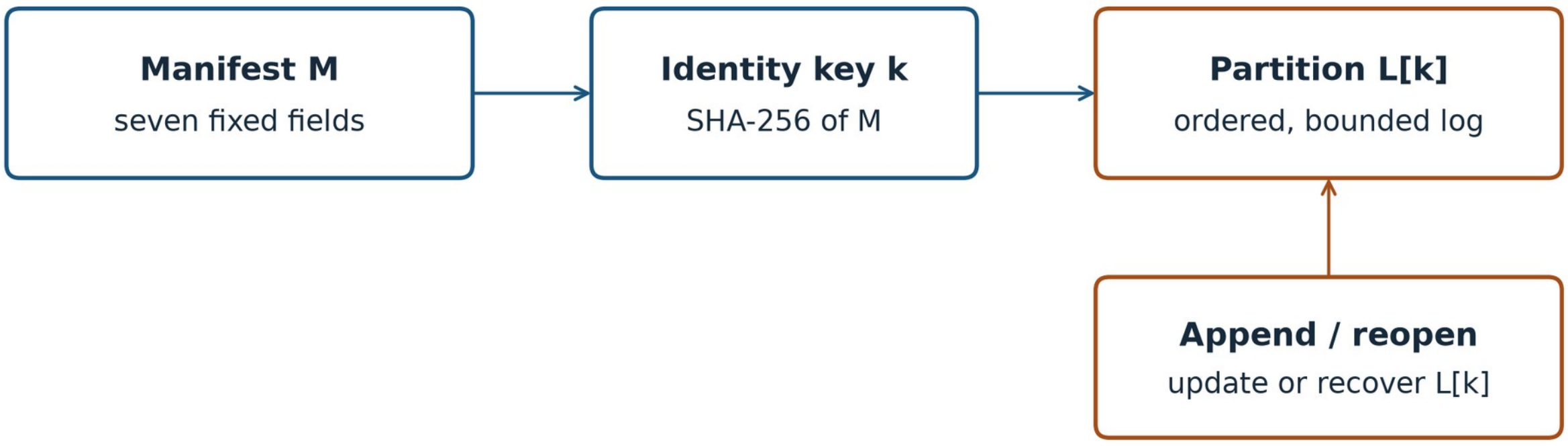

Fig. 1. A manifest derives the key for a bounded partition. Append updates the partition and reopen recovers its committed contents.

Definition 2 (transitions). Write $S = (L, V, C)$. $V$ records the active views and $C$ records the capacities assigned to keys. $L$ maps keys to retained sequences, with missing entries denoting empty sequences. The suffix function returns the last $c$ entries or the entire sequence when shorter. For Append($i$, $e$) with view $i$ bound to $(k, c)$, the next state is $(L[k \mapsto \text{suffix}(c, L[k] + [e])], V, C)$. A successful append has committed. Reopen($i$) replaces only the handle for $i$. Its observed next state is $(L, V, C)$, with the same key and capacity. The closed handle is transient.

Bind($i$, $M'$, $c'$) is enabled when $M'$ has the specified field types and $c'$ is a positive integer. For $k' = H(M')$, $c'$ must equal $C[k']$ if registered, or cover all retained rows if unregistered. On success the transition sets $V[i]$ to $(M', k', c')$, registers $C[k']$ if necessary and leaves $L$ unchanged. The caller chooses $c'$, which is independent of the manifest digest. A changed manifest with a different digest selects a different partition without relabeling rows.

Refused Bind emits a policy error and leaves $(L, V, C)$ unchanged. Refusal follows when a guard fails. The adapter observes ValueError and no new handle on such a request. It observes a fresh handle for successful Bind or Reopen. The same abstract view can therefore have different concrete handles at successive operation boundaries. An I/O failure is outside the live transition relation.

Manifest-key invariant. At binding $k = H(M)$. These transitions leave $M$ and $k$ fixed, so $k = H(M)$ holds after append and reopen. Bind establishes the relation for its new view. This uses the same proof pattern as the consolidation study.

Retention invariant. For each key with a registered capacity $c$, the sequence has length at most $c$. On an initially empty database this follows when Bind assigns the first capacity. On adoption, Bind checks that the retained sequence fits. Append then retains exactly the newest $\min(c, n)$ events in committed insertion order, where $n$ counts the initial available events and all subsequent appends to that key. Reopen and refused requests leave the sequence intact.

Partition isolation. The initial sequence can be empty or adopted from an earlier log. Each append updates exactly $L[k]$ for the named view. Reopen and Bind leave the committed sequences intact. By induction, each key's sequence depends on its own initial sequence and appends to that key.

Definition 3 (observations). The abstraction maps committed SQLite rows to sequences by identity_hash and ascending row identifier. For the base store, the count and reversed recent query must agree with the abstract sequence. For managed binding, the observation comprises the active handle's key, the committed row sequences, the currently registered capacity map and the success or refusal of the request. A concrete step conforms when its observed result and projected next state match the labelled model transition. More precisely, let $\alpha(q)$ be the projected state $(L, V, C)$ of concrete state $q$. For each tested action $a$, the observed result and $\alpha(q')$ must equal the result and projected next state of the abstract transition from $\alpha(q)$ labelled $a$. The view projection retains $k$ and obtains $c$ from $C[k]$. The adapter validates the seven fields and computes the key before applying the projected transition. After binding, append and reopen depend on the selected key and capacity. The manifest is consulted on the next bind. The ordered-sequence oracle is executable independently of SQLite. The Python identity encoder is shared with the reference implementation. The fixed Python and JavaScript vectors separately check serialization. Table 2 identifies the adapter operations.

### 3.2 Implementation and import checks

The reference uses SQLite [28]. The record operation inserts one row, prunes excess rows for the same identity_hash by oldest insertion identifier, then commits. The recent and count queries select the same key. Persistent stores open the database with write-ahead logging. The legacy indexes contain timestamp fields, while the retention and recent-record operations order by row identifier. The managed layer requires a persistent database path, checks field types at its API and registers a key's capacity in a SQLite metadata table within a transaction and refuses a conflicting request. Registration commits before the view opens. A later I/O failure can leave a capacity entry without an open view and is outside the live transition relation. The unchanged base store accepts a key and capacity supplied by the caller. Its unmediated handles are outside the managed contract. Table 2 maps the live transitions to their observables.

The offline archive has a manifest, configuration files, the SQLite snapshot, version metadata and a detached Ed25519 signature [29]. The signature covers a digest of the designated member contents. The importer checks the signature using the supplied key and recomputes the identity key from the fields carried in the manifest. The check relates two values inside the archive and is conditional on the caller's trust in the supplied key.

Table 2. Live state transitions and reference observables.

| Operation | Model effect | Reference observable |
| --- | --- | --- |
| Append | Retain the newest $c$ records at $k$. Other keys stay fixed. | EpisodicMemory.record followed by recent and count. |
| Reopen | Recover committed $L[k]$ with the same $c$. | Close the handle and reopen the same database, key and capacity. |
| Bind | Select $L[H(M')]$ with its registered capacity. | The managed layer reads or registers the capacity before opening a view. |
| Refused bind | Keep the active binding and committed sequences. | The managed layer reports a policy error and returns no new view. |

### 3.3 Trust and migration boundary

The assets are the designated snapshot members and the recorded manifest key. The caller provides a trusted public key and chooses the target directory. Under that trust assumption, the verifier authenticates the digest computed over the designated member names and contents in fixed order, then tests the recorded key against the carried manifest. A failed signature or manifest check terminates before installation. Successful verification permits the reference copy step. The caller is responsible for destination policy.

At export the configuration hash fields are supplied by the caller. Neither export nor import derives those fields from the archived configuration files. Import checks no pre-existing destination identity, row-level ownership or snapshot freshness. An authorized signer and a closed source database are assumptions of the evaluated workflow. Key compromise, active writers, confidentiality, replay policy and recovery from a partial multi-file installation are outside this contract.

The planned-update caller starts with a closed source, a private stage and a fresh final path in a caller-controlled parent. The export wrapper checks for visible SQLite sidecar files. The caller supplies a closed database. Kramer and Magee model when a component can reach quiescence for dynamic reconfiguration [30]. Vandewoude et al. give a less disruptive condition for updating components in a running system [31]. Here closure is a precondition of export. The sender writes the legacy archive and a separate versioned signed receipt. The receipt carries the signer fingerprint, expected manifest key and archive digest. It also includes the ordered per-file digest records. Each record contains the file-name length, the file name and its fixed-size SHA-256 digest.

The receiver verifies the receipt under its trusted key and compares the recorded manifest key with the planned key. It copies the archive to private staging and checks that copy against the receipt before invoking the legacy importer. After import, the receiver reconstructs the per-file records from the installed files. The wrapper checks the carried manifest, configuration digests and version metadata. It invokes the caller's read-only capacity and row inspection, then rechecks the signed member records before renaming the verified stage to the fresh destination on the same filesystem. To verify the published bytes again, the caller retains the separate signed receipt.

The destination parent is controlled by the caller. The wrapper checks occupancy at entry. The parent remains under the caller's control through rename. Refusal or an ordinary error before rename leaves a fresh final name absent. The rename publishes the directory whose designated signed files were verified. This claim concerns those files. The workflow excludes concurrent changes to the destination or power loss during publication.

### 3.4 Restore transition model

A restore state is (attempt, status, completed gates, visibility). Visibility is absent, existing or verified. Each attempt starts with an empty gate prefix. A fresh path starts in running status. An occupied path enters occupied status before any receipt check. The caller supplies the key, planned manifest, expected policy and rows, and controls the destination parent. Table 3 lists the checks and refusal fixtures.

Table 3. Restore gates and local refusal observations.

| Gate | Condition and observation | Refusal evidence |
| --- | --- | --- |
| Receipt | Signature, signer fingerprint and planned key match. | Wrong key or expected manifest. |
| Archive | Private archive copy matches the receipt digest. | A different valid archive. |
| Copy | Legacy import copies to staging and returns the planned key. | Archive signed under a different test key. |
| Members | Installed files match signed member records. | Controlled file write after successful copy. |
| Inspection | Wrapper checks configuration and calls the capacity and row inspection. | Signed configuration drift, callback stop or incidental write. |
| Publish | Receiver renames the verified stage to the fresh final name. | Rename-error double. |

The prefix records gates passed before the refusing gate. A passing gate extends the prefix emitted by the implementation. A refusal preserves it and leaves the final path absent. A retry from refusal starts a fresh attempt. A request to a visible path leaves its visibility unchanged. The publication transition requires the receipt, archive, copy, members and inspection prefix and a successful rename. Only that transition changes absence to verified visibility. The model assumes the destination parent is free of competing writes throughout each attempt. Table 4 defines the transition rules.

Table 4. Restore transition rules.

| Source status | Event | Next observation |
| --- | --- | --- |
| Running | Next check passes | Extend the prefix. Path stays absent. |
| Running | Any gate refuses | Keep the prefix. Path stays absent. |
| Running | Rename passes after required checks | Extend the prefix and expose the verified directory. |
| Refused | Retry | Start the next attempt with an empty prefix and absent path. |
| Published or occupied | Reuse | Reject the next attempt before receipt. Preserve the visible path. |

Figure 2 shows the restore transitions and the archive refusal followed by a successful retry recorded in Online Resource 1. In the first attempt, only the receipt gate passed. The archive mismatch left the final path absent. The second attempt started with an empty prefix and passed all six gates.

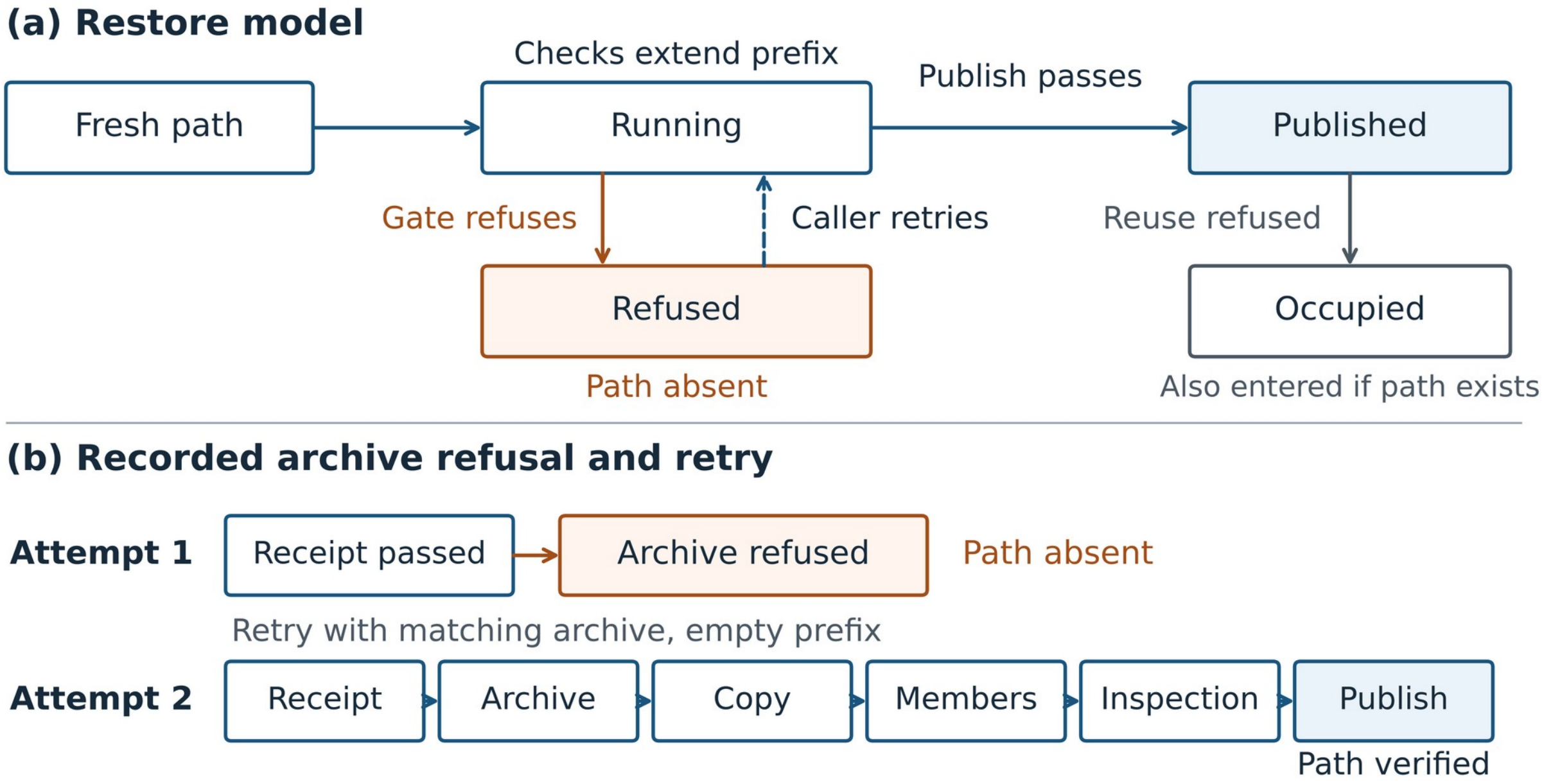

**Fig. 2** Restore transitions and a recorded retry. (a) Model states and outcomes. (b) Archive refusal and successful retry from the witness map

The executable model explores at most two attempts and reaches 29 states and 32 transitions. It checks prefix order, preservation of an occupied path, retry reset and publication only after inspection. An early publication edge added without changing the gate spec violates the publication invariant. From the fresh initial state the pass path exposes one refusal case at each gate. The caller invokes the stateless restore function again for a second attempt. The test driver reads the model edges to obtain the expected prefixes, supplies a fixture at each gate, and compares the reported prefix and final-path observation with the model. This projection applies to staged updates with a private work area, observable gate completions and one publication action. The SQLite prototype supplies concrete checks and failure fixtures for those conditions.

# 4 Reference evaluation

## 4.1 Log conformance and snapshot recovery

We use an executable reference model to check implementation traces, following model-based testing [32, 33]. We compare observed outputs with a labelled transition model [34]. Bounded exploration exposes counterexamples within the chosen scope [35]. The following comparisons cover the stated schedules. Each trace starts with a fresh disk-backed database. The baseline alphabet pairs each of append and reopen with either of two keys. We enumerate all 1,024 length-five schedules for each capacity (1, 2 and 3). Event timestamps are out of order. Both views are checked after each step, including the one that stays open during reopen. The 3,072 traces yield 15,360 transitions and 30,720 partition observations. All match the ordered-list oracle.

At each capacity 32 traces write neither key, 422 write one and 570 write both. At each capacity 752 traces contain a reopen without an earlier append to the same key and 672 contain a reopen with a prior append. These sets overlap. At capacities 1, 2 and 3, 672, 212 and 32 traces require pruning. Five steps allow two appends beyond capacity 3 on one key. The five-step baseline cannot prune both keys in the same execution at capacities 2 and 3. A fixed 30-step witness fills and prunes three keys with mixed capacities. A separate equal-timestamp witness retains insertion order after reopen. We also run 16 seeded traces of 308 steps across an original manifest and seven single-field variants. Each schedule forces pruning under capacities 1 through 8, then mixes appends and reopens. Every observation matches the model in these sampled schedules. Seeded sampling supplements the exhaustive bounds, as property-based random testing also uses generated inputs [36].

The managed binding campaign checks 6,250 five-step traces and 31,250 transitions. It enumerates append, reopen, bind the original manifest, bind a manifest differing only in runtime_version and request a mismatched capacity for the active key. Each schedule runs with capacity pairs (1, 2) and (2, 3). Across the schedules, all 6,250 mismatched requests are refused, with 3,125 per capacity pair. There are 4,202 traces with a refusal and 1,642 that revisit the original key. Each conflicting request proposes the active key's registered capacity plus one. After each step, the oracle compares both partitions, the active key and the entire registered policy map. The campaign maintains one active handle. A separate two-view check confirms that two compatible handles share committed rows and an incompatible request leaves the log usable.

To test whether the oracle can discriminate incorrect behaviour, we use three test doubles that change retention by one event, order returned records by event time or report an empty count immediately after reopen. The same three witness traces pass on the unchanged implementation and fail on their respective test doubles. The oracle shares the stated specification, so agreement assesses implementation conformance. The fixed-input argument is structural and separate from the observations.

We characterize three policies using the same reference implementation and update with a separate database per policy. An unkeyed log exposes the old rows to the revised configuration. A manifest-keyed store selects an empty partition but accepts a conflicting capacity for the original key. The managed layer separates the two configurations and refuses the capacity conflict. In a separate legacy adoption case, all five retained records survive one refusal for an undersized capacity and two invalid requests, followed by a compatible bind.

The original reference suite passes 13 tests. A local planned update writes 1,000 events at capacity 50, closes the source and transfers a valid archive and receipt between two directories. The ordered-sequence model supplies expected rows and capacities at closure, and read-only SQL verifies those expectations before export and after restore. The snapshot also includes three records for an earlier configuration. A different planned manifest or trusted key stops at the receipt gate. A different valid archive stops at the archive gate. An archive valid under a different test key is refused at copy because the importer and receipt use the same supplied trusted key. The rename refusal uses a deterministic test double. The members refusal follows an actual change to a staged file after successful import in a controlled fixture, and inspection refusal follows a stopped callback. A signed archive with stale declared configuration metadata also reaches and fails inspection. Each refusal matches the model prefix and leaves the path absent. A callback that inadvertently changes a signed file also stops at inspection.

Each refusal case is applied on both attempts. An archive refusal is also followed by success, a published path refuses reuse, and an initially occupied path refuses both calls. After matching status, prefix and visibility, the test driver maps these observed calls to all 32 edges of the two-attempt abstract model. The witness map in Online Resource 1 lists the scenario-to-edge mapping. The implementation emits passed gates. The driver classifies each call by its outcome and the final path, then maps the sequence of observations to a model path. The reuse case uses a separately published directory. Digest comparison confirms that refusing reuse preserves its signed members. In the directory published by the successful retry, the caller opens the database in read-only immutable mode and verifies both capacity entries, 50 target records, three historical records and no records under the changed key. Its signed members also remain unchanged. Both refusals for a path occupied before the first attempt preserve its original file.

Online Resource 1 separately archives 100 descriptive measurements of the earlier import function. Its optional timing plot is regenerated from that series. Those observations do not measure the signed restoration workflow. Table 5 relates each restoration and log property to its evidence and scope.

Table 5. Model properties, implementation checks and scope.

| Property | Concrete observation | Scope |
| --- | --- | --- |
| Partition and retention | Log rows, key and registered policies match after each step. | Single-handle schedules with separate two-handle and legacy witnesses. |
| Archive authentication | Receipt and archive mismatches leave the path absent. | Caller-trusted signing key and a closed source. |
| Staged verification | Model-derived copy, members and inspection refusals match exact prefixes. | Controlled failures with a private stage. |
| Publication | Rename refusal leaves no path. Success, reuse and read-only verification preserve member digests. | Same local filesystem and caller-controlled parent. |

## 5 Discussion and limitations

Consider a navigation service whose controller is replaced during scheduled maintenance. If the declared runtime version changes, the new service opens its own event partition. If the previous version resumes, the caller can verify the saved partition and its capacity before making that directory visible. This example concerns the storage checks available to the operator. The retention rule determines which events survive a planned restart. The trusted receipt binds the archive digest and planned configuration key. The wrapper checks the designated files. The model also requires a match between the expected and observed records before publication. A broader deployment would need its own key and destination policy, compatible handling of active database writers and a recovery strategy for installation.

We distinguish the evidence at the level of the model, the implementation and the deployment, following the general validity distinctions in [37]. The append/reopen traces cover all sequences of length five over the specified alphabet and capacities. The managed campaign exercises two manifests and two capacity pairs. The snapshot recovery run uses one local machine with synthetic records. Its conditions exclude concurrent writers, crash recovery, network transfer and controller reactivation. Industrial use of formal specification and model checking includes finding design problems in distributed services [38]. Here the model supplies concrete observations to check in a bounded local workflow.

## 6 Conclusion

The live model identifies which retained partition a planned configuration can open and when the managed layer refuses a capacity change. The restore model specifies the checks that precede publication. The two finite conformance campaigns and the staged local workflow delimit the evidence for those decisions under the stated conditions.

## Statements and declarations

**Use of language models.** During revision, large language models supported internal manuscript review and helped draft text and verification code. The reported observations came from running the supplied programs. The authors are responsible for the final manuscript, code and results.

**Data and code availability.** Online Resource 1 includes the earlier reference code and regression tests as an identified snapshot (https://github.com/s20sc/persistent-episodic-memory, commit 05bcaab63f86b567b96bf18400c1a760d0fc9400). The archive includes the model, serialization vectors, snapshot checks, timing harness and raw measurements for the earlier import function. The reproduction command uses Python 3.12 and Node.js 20 or later. We checked it with Python 3.12.13 and Node.js 26.5.0.

**Author contributions.** Xue Qin contributed to conceptualization, software, investigation, project administration and writing the original draft. Simin Luan contributed to software and validation. Cong Yang contributed to conceptualization, supervision and review and editing. Zhijun Li contributed to supervision.

**Funding.** The authors received no funding for this work.

**Competing interests.** The authors declare that they have no known competing financial interests or personal relationships that could have appeared to influence the work reported.